\documentclass[amsmath]{aastex702}

\usepackage{graphicx}
\usepackage{xcolor}
\usepackage{url}

\newcommand{\xmm}{\textit{XMM-Newton}}
\newcommand{\chandra}{\textit{Chandra}}
\newcommand{\cat}{5XMM-DR15}
\newcommand{\kev}{\,keV}
\newcommand{\ergs}{erg\,cm$^{-2}$\,s$^{-1}$}
\newcommand{\nh}{$N_{\rm H}$}

\shorttitle{Planetary nebulae in 5XMM-DR15}
\shortauthors{Yuan et al.}

\AtBeginDocument{\def\natexlab#1{}}

\begin{document}

\title{Galactic and Magellanic Cloud Planetary Nebulae \\ in the \cat{} Serendipitous Source Catalogue: \\
Detection Statistics,
Upper Limits, and New X-ray-Emitting Candidates}

\author[0009-0005-6854-9619]{Haoyang Yuan}
\affiliation{Laboratory for Space Research, The University of Hong Kong, Hong Kong, P.~R.~China}
\affiliation{Department of Physics, The University of Hong Kong, Hong Kong, P.~R.~China}
\affiliation{Department of Automation, Tsinghua University, Beijing, P.~R.~China}
\email{yuanaa@connect.hku.hk}

\author[0000-0002-2062-0173]{Quentin A. Parker}
\affiliation{Laboratory for Space Research, The University of Hong Kong, Hong Kong, P.~R.~China}
\email{quentinp@hku.hk}

\correspondingauthor{Martin A. Guerrero (mar@iaa.es)}
\author[0000-0002-7759-106X]{Martin A.\ Guerrero}
\affiliation{Instituto de Astrof\'{\i}sica de Andaluc\'{\i}a, IAA-CSIC,
Glorieta de la Astronom\'{\i}a s/n, E-18008 Granada, Spain}
\email{mar@iaa.es}

\author[0000-0002-7895-7430]{Yuduo Guo}
\affiliation{Department of Automation, Tsinghua University, Beijing, P.~R.~China}
\affiliation{College of Artificial Intelligence, Tsinghua University, Beijing 100084, P.~R.~China}
\email{gyd@tsinghua.edu.cn}

\begin{abstract}
Only a few tens of the $\sim$4000 Galactic planetary nebulae (PNe) are known X-ray sources, almost all detected in pointed observations.
We cross-match 3443 HASH True PNe with \cat{}, the fifth-generation \xmm{} serendipitous source catalogue.
The EPIC fields cover 640 PNe: 249 Galactic and 391 in the Magellanic Clouds.
Point-like or diffuse catalogue sources within the nebular extent match 19 Galactic PNe, compared with $3.2\pm1.8$ expected by chance.
Vetting leaves 14 counterparts: 12 of the 14 known X-ray PNe in the fields and two new candidates, Sa\,3-128 and WeBo\,1.
Six of the 231 serendipitously covered Galactic PNe are detected (2.6\%), about five times the eRASS1 rate; two are new.
For 157 undetected Galactic PNe, the median 0.2--2\kev{} 3$\sigma$ upper limit for an absorbed APEC plasma is $4.6\times10^{-15}$\,\ergs{}.
Sa\,3-128 has an absorbed $kT=0.63^{+0.06}_{-0.07}$\kev{} plasma, with \nh{} consistent with the total Galactic column and no significant variability over 14 years.
WeBo\,1 has $kT=2.0^{+0.8}_{-0.7}$\kev{}, consistent with a corona on its active giant companion.
Serendipitous observations of three known X-ray PNe, NGC\,6543 (2019), BD+30$^\circ$3639 (2013) and Hb\,5 (2018), provide EPIC spectra not reported before.
NGC\,6543 has $kT=0.150^{+0.007}_{-0.005}$\kev{}, with no significant change in temperature, flux or image peak since 2002.
The flux of Hb\,5 is unchanged since 2003.
\end{abstract}

\section{Introduction} \label{sec:intro}

Some planetary nebulae (PNe) show X-ray emission from hot bubbles, point sources at their central stars (CSPNe), or both.
Hot bubbles produce soft, diffuse X-rays ($T\sim1$--$3\times10^6$\,K) as the nebular shell confines the shocked fast stellar wind \citep[e.g.,][]{Steffen2008,Toala2014,Toala2016}.
Central point sources often have harder spectra attributed to stellar-wind shocks, coronae of late-type companions, or accretion in binary systems \citep[e.g.,][]{Guerrero2001,MontezHFG1DS1LOTR5,ChanPlaNS3}.
The ChanPlaNS survey \citep{ChanPlaNS1,ChanPlaNS2,ChanPlaNS3} and other pointed \chandra{} and \xmm{} observations have identified $\approx40$ X-ray-emitting Galactic PNe (XPNe).
Almost all are nearby ($d\lesssim2$\,kpc) and were observed as targets \citep[see the compilations in][]{Yuan_2025,Yuan2026IC1297}.

\citet{Yuan_2025} cross-matched the HASH PN database \citep{HASH2016} with the first SRG/eROSITA All-Sky Survey \citep[eRASS1;][]{2021A&A...647A...1P,2024A&A...682A..34M}
and detected 7 of the 1430 True PNe in the western Galactic hemisphere (0.5\%) at an empirical sensitivity of $\approx2\times10^{-14}$\,\ergs{}.
Here we search \cat{}, the first release of the fifth-generation \xmm{} serendipitous source catalogue, for X-ray counterparts of PNe.
The \xmm{} Survey Science Centre built \cat{} by stacking overlapping EPIC observations \citep{XMMSSC2026,Traulsen2019,Webb2020} from the \xmm{} archive \citep{Jansen2001}.
The archive covers a much smaller sky area than eRASS1, but is deeper because the individual \xmm{} EPIC pointings have longer exposure time than eRASS1.
We use the catalogue to measure PN detection rates, constrain undetected emission and identify new counterparts.
We also analyse the EPIC events of the two new candidates, Sa\,3-128 and WeBo\,1, and of serendipitous observations of three known XPNe:
NGC\,6543 in 2019 \citep{Chu2001}, BD+30$^\circ$3639 in 2013 \citep{Kastner2000} and Hb\,5 in 2018 \citep{Hb5XMMNewton}.
To our knowledge, the EPIC spectra from these three observations have not been reported before; we compare them with earlier X-ray observations of the same PNe.

Section~\ref{sec:data} defines the sample and matching methods. Section~\ref{sec:results} presents the
catalogue results and spectra by source class. Section~\ref{sec:discussion} discusses survey depth, the comparison with
eROSITA and the candidate emission, and Section~\ref{sec:summary} summarises the findings.

\section{Data and Cross-matching} \label{sec:data}

\subsection{Sample and EPIC coverage}

We use 3443 HASH True PNe, with their nebular centres, major angular diameters ($D_{\rm maj}$) and available CSPN positions \citep{HASH2016}.
The Magellanic Cloud (MC) sample includes objects within $6^\circ$ of the LMC centre or $3.5^\circ$ of the SMC centre, plus
rp2287, rp2288 and rp2322 at $6.0^\circ$--$7.3^\circ$ from the LMC centre. All others are treated as Galactic.

The \cat{} catalogue lists 818\,656 unique sources from 14\,616 \xmm{} EPIC observations grouped into 5303 stacks.
The detection likelihood \texttt{STACK\_DET\_ML} comes from the joint five-band fit across observations.
The flux \texttt{EP\_FLUX} uses an absorbed power-law conversion with photon index
$\Gamma=1.7$ and hydrogen column $N_{\rm H}=3\times10^{20}$\,cm$^{-2}$ \citep{Rosen2016,Webb2020}.
The hardness ratios are ${\rm HR}_i=(R_{i+1}-R_i)/(R_{i+1}+R_i)$, where $R_1$, $R_2$ and $R_3$
are count rates in the 0.2--0.5, 0.5--1 and 1--2\kev{} bands, respectively; the catalogue combines the camera-specific ratios.

Catalogue fluxes of nine known XPNe in the compilation of \citet{Yuan2026IC1297} exceed their published observed fluxes
by a median factor of 1.54. We therefore use $\texttt{EP\_FLUX}/1.54$ when comparing soft fluxes.

\begin{figure*}[t]
\centering
\includegraphics[width=0.95\textwidth]{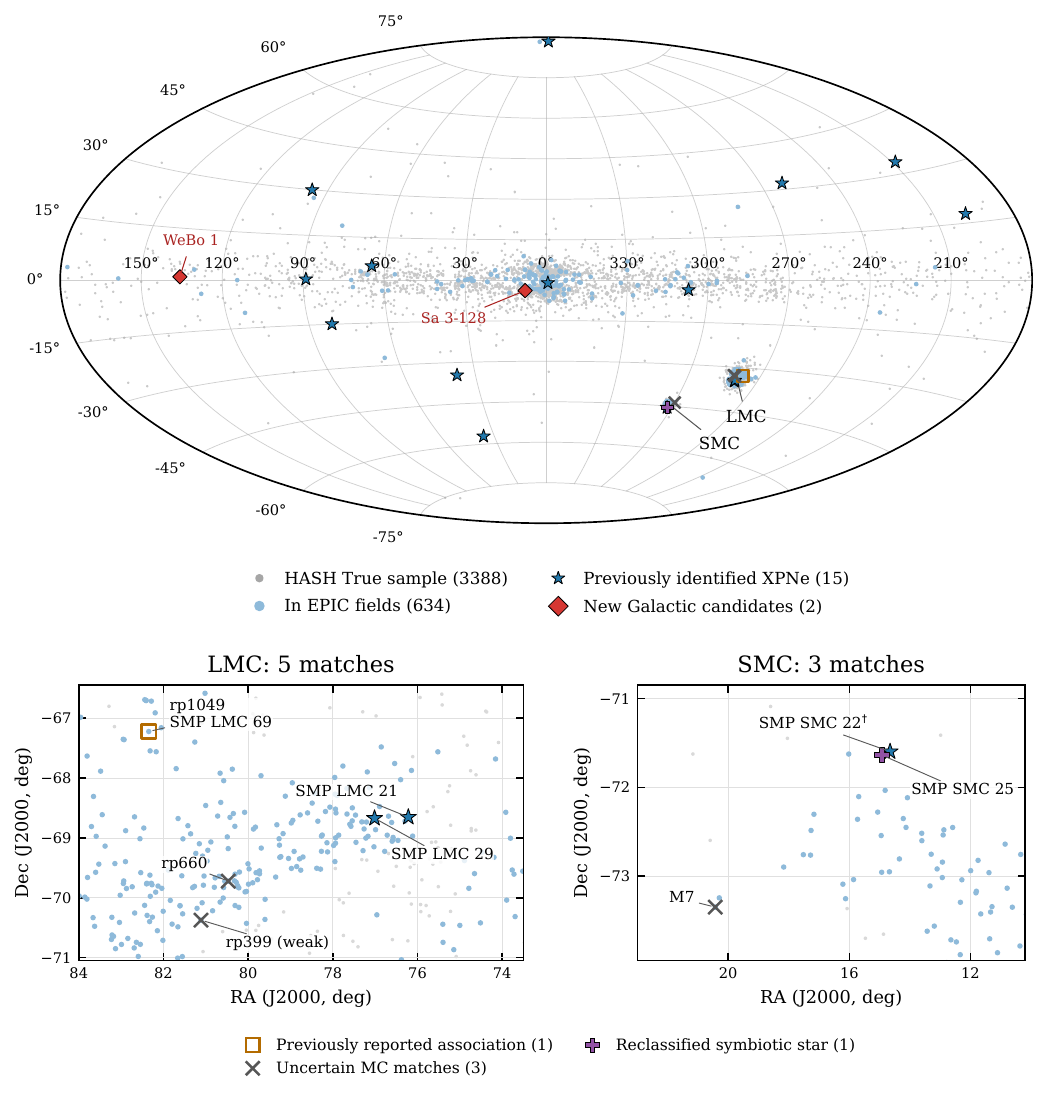}
\caption{Sky distribution of the 3443 HASH True PNe in Galactic coordinates (top) and the eight Magellanic Cloud
matches in equatorial coordinates (bottom). The dagger marks the disputed PN classification of SMP\,SMC\,22 (Table~\ref{tab:det}).}
\label{fig:sky}
\end{figure*}

We find 640 PN centres within $14'$ of EPIC pointings: 249 Galactic and 391 in the MCs (Figure~\ref{fig:sky}).
The Galactic sample is concentrated toward the bulge, with a median summed exposure of 33\,ks
and a median aim-point offset of $7.7'$.

An observation targets a PN if it points within $2'$ of the PN or names it as its target.
Of the covered Galactic PNe, 23 have at least one targeted observation and 231 have at least one serendipitous observation; five have both.
Each detection rate is the fraction of PNe in a group that are detected in that group's observations.
Rate uncertainties are two-sided 95\% Clopper--Pearson intervals \citep{ClopperPearson1934}.

\subsection{Positional matching} \label{sec:match}

CSPN X-ray counterparts must lie within $\max(3'',3.44\sigma)$ of the CSPN, where $\sigma=[(\texttt{RADEC\_ERR}/\sqrt{2})^2+(0.88'')^2]^{1/2}$ includes the systematic uncertainty of the uncorrected catalogue positions
\citep{XMMSSC2026}.
The radius $3.44\sigma$ encloses 99.7\% of a two-dimensional Gaussian.
For PNe without a listed CSPN, the search radius about the nebular centre is
$[(3.44\sigma)^2+d^2]^{1/2}$, where $d=\min[\max(3'',0.05D_{\rm maj}),10'']$ allows for centre uncertainty.
Extended sources (\texttt{EXTENT}$>0$) with \texttt{SUM\_FLAG}$<3$ match PNe of
$D_{\rm maj}\le300''$ within $D_{\rm maj}/2+3.44\sigma$ of the nebular centre.

The chance-coincidence probability is $P_{\rm chance}=1-\exp(-\pi\rho R^2)$ for search radius $R$ and local
catalogue density $\rho$, measured in an annulus from $\max(D_{\rm maj}/2+30'',60'')$ to $4'$ around the PN.
In 500 controls, positions shifted by $45''$--$120''$ beyond each nebular edge, preserving its size and CSPN geometry,
yield $3.2\pm1.8$ point-source or diffuse matches, compared with 19 at the true positions.

\label{sec:vetting}

Because \texttt{SUM\_FLAG}$<3$ does not guarantee a genuine source \citep{XMMSSC2026}, we vet each match with the X-ray
images, quality flags, published identifications and, for new associations, Gaia counterparts\footnote{
Gaia separations use DR3 positions at epoch 2016.0.
Parallaxes are not corrected for the zero point.
}; only known X-ray PNe and new candidates enter the detection statistics (Table~\ref{tab:det}).
In this work, the catalogue classifier \texttt{CLASSX} \citep{Tranin2022} is not used, as it assigned seven of the 12 known XPNe to be AGNs.

\subsection{Upper limits and distances} \label{sec:ulmethods}

We derive observed 0.2--2\kev{} flux upper limits for the 157 PNe with EPIC-pn upper limits in the initial HILIGT query
\citep{Saxton2022}, using each PN's deepest observation.
In that observation, we model the counts in a $30''$-radius aperture and a masked $60''$--$120''$ background annulus
in the 0.2--0.5, 0.5--1 and 1--2\kev{} bands. The model is a solar-abundance APEC plasma \citep{Smith2001,Foster2012}
at $kT=0.1$\kev{} and $N_{\rm H}=10^{21}$\,cm$^{-2}$, folded through the pn responses with exposure and
point-spread-function (PSF) corrections. The one-sided 3$\sigma$ limit encloses 99.865\% of the Poisson flux
posterior, with a uniform non-negative flux prior and a Jeffreys prior for the marginalised background.
The limits apply to unresolved emission at the PN position, not to diffuse emission across an entire nebula.

We calculate $L_{\rm X}=4\pi d^2F_{\rm X}$ using, in order, Gaia geometric CSPN distances
\citep{BailerJones2021,GonzalezSantamaria2021} with $\varpi/\sigma_\varpi\ge5$ and renormalised unit weight error
RUWE$<1.4$ (6 PNe), the statistical distances of \citet{StanghelliniHaywood2010} (29 PNe), or 8\,kpc for bulge PNe\footnote{
The bulge criteria are $|l|,|b|<10^\circ$, $D_{\rm maj}<20''$ and, where measured, $S_{5\,\rm GHz}<100$\,mJy.
} (64 PNe).

\subsection{Spectral reduction and fitting} \label{sec:spectralmethods}
The EPIC data were reprocessed with SAS\,22.1 \citep{Gabriel2004} using the SAS tasks \texttt{epproc} and \texttt{emproc}.
Flares and high-background periods were identified from single-pattern light curves above 0.4 cts~s$^{-1}$ for EPIC-pn (10--12\kev{}) or 0.35 cts~s$^{-1}$ for EPIC-MOS ($>10$\kev{});
the Sa\,3-128 exception is described in Section~\ref{sec:sa3128}.
We retained 0.2--12\kev{} events with PATTERN$\le4$ (EPIC-pn) or $\le12$ (EPIC-MOS) and standard \texttt{\#XMMEA} flags.
The response matrices were computed using the SAS tasks \texttt{rmfgen} and \texttt{arfgen} with point-source ancillary responses.

The spectra were fitted jointly in Sherpa \citep{Freeman2001,Fruscione2006} with XSPEC models
\citep{Arnaud1996}, using the W-statistic for Poisson source and background counts \citep{Cash1979,Wachter1979}.
Unless noted otherwise, fits cover 0.3--7\kev{}.
The baseline model is \texttt{tbabs}$\times$APEC, with abundances from \citet{wilm00} and cross-sections from \citet{vern96};
1T and 2T denote one- and two-temperature plasmas. Candidate epochs share absorption and temperature but have
separate normalisations relative to the reference observations specified in Section~\ref{sec:candidates}.
Errors are 1$\sigma$ unless stated otherwise.
These are determined from covariance estimates or single-parameter profiles ($\Delta W=1$; 3.84 for 95\% intervals) in which the other parameters are re-optimised.
The model comparisons adopted a Bayesian information criterion (BIC) with value $\mathrm{BIC}=W+k\ln n$
\citep{Schwarz1978}, with $k$ free parameters and $n$ the total number of grouped spectral bins used in the fits.

Applying this procedure to NGC\,7293, LoTr\,5 and Hb\,5 reproduces their published observed fluxes within 10\%.

\section{X-ray counterparts and spectral properties} \label{sec:results} \label{sec:spectra}

Table~\ref{tab:det} lists the 27 PNe (19 Galactic, 8 in the MCs) with a point-source or diffuse \cat{} counterpart.
Among the 249 covered Galactic PNe, we retain 14 X-ray counterparts: 12 known XPNe and two new candidates,
Sa\,3-128 and WeBo\,1 (Table~\ref{tab:det}).
Nine are detected in observations that targeted them and six in observations
that did not: the known XPNe BD+30$^\circ$3639, Hb\,5, LoTr\,5 and NGC\,6543, and the new candidates Sa\,3-128 and WeBo\,1.
NGC\,6543 has both pointed and serendipitous observations.
\label{sec:ul}
For the 157 Galactic PNe without X-ray counterpart (Table~\ref{tab:ul}), the median observed 0.2--2\kev{} APEC 3$\sigma$ flux limit is $4.6\times10^{-15}$\,\ergs{}.

\setlength{\tabcolsep}{3pt}
\begin{deluxetable*}{llccrrrrrcccll}
\tabletypesize{\scriptsize}
\tablecaption{X-ray matches to the HASH sample\label{tab:det}}
\tablehead{
\colhead{PN} & \colhead{PN G} & \colhead{5XMM J} & \colhead{Sep.} & \colhead{ML} & \colhead{$N$} & \colhead{EP\_FLUX} &
\colhead{HR1} & \colhead{HR2} & \colhead{Ext.} & \colhead{Tgt} & \colhead{Type} & \colhead{Cl.} & \colhead{Ref.} \\
\colhead{} & \colhead{} & \colhead{} & \colhead{($''$)} & \colhead{} & \colhead{} & \colhead{($10^{-14}$\,\ergs)} &
\colhead{} & \colhead{} & \colhead{($''$)} & \colhead{} & \colhead{} & \colhead{} & \colhead{}
}
\startdata
\cutinhead{Galactic, previously known X-ray PNe}
BD+30 3639 & 064.7+05.0 & J193445.1+303057 & 1.0 & 38872 & 1 & 73.10$\pm$0.95 & +0.13 & -0.75 & \nodata & N & D & K & 1 \\
NGC 7293 & 036.1-57.1 & J222938.3-205013 & 2.9 & 3279 & 1 & 11.49$\pm$0.48 & +0.69 & -0.37 & \nodata & Y & P & K & 2 \\
NGC 7009 & 037.7-34.5 & J210410.9-112148 & 0.3 & 6134 & 1 & 10.49$\pm$0.35 & +0.06 & -0.91 & \nodata & Y & D & K & 3 \\
LoTr 5 & 339.9+88.4 & J125533.7+255331 & 0.7 & 3343 & 1 & 10.16$\pm$0.70 & +0.62 & -0.20 & \nodata & N & P & K & 4 \\
NGC 2392 & 197.8+17.3 & J072910.8+205443 & 0.9 & 2182 & 1 & 9.49$\pm$0.49 & -0.14 & -0.61 & \nodata & Y & P+D & K & 5,6 \\
NGC 6543$^g$ & 096.4+29.9 & J175833.4+663759 & 0.4 & 11218 & 14 & 9.29$\pm$0.25 & -0.11 & -0.94 & \nodata & Y & P+D & K & 7,2 \\
NGC 5189 & 307.2-03.4 & J133339.0-655841 & 39.9 & 1318 & 1 & 7.06$\pm$1.07 & -0.19 & -0.96 & 24 & Y & D & K & 8 \\
NGC 3242 & 261.0+32.0 & J102446.1-183831 & 0.8 & 2425 & 1 & 6.58$\pm$0.34 & -0.10 & -0.91 & \nodata & Y & D & K & 9 \\
Abell 30 & 208.5+33.2 & J084653.5+175245 & 0.7 & 2954 & 1 & 5.77$\pm$0.44 & -0.92 & -0.73 & \nodata & Y & P+D & K & 10 \\
Abell 78 & 081.2-14.9 & J213529.4+314145 & 0.2 & 742 & 1 & 2.07$\pm$0.28 & -0.82 & -0.12 & \nodata & Y & P+D & K & 11 \\
NGC 7026 & 089.0+00.3 & J210618.4+475113 & 8.4 & 121 & 1 & 1.88$\pm$0.43 & -0.03 & -0.81 & 7 & Y & D & K & 12 \\
Hb 5 & 359.3-00.9 & J174756.3-295936 & 3.6$^c$ & 229 & 2 & 1.84$\pm$0.87 & +0.67 & -0.18 & 7 & N & D & K & 13 \\
\cutinhead{Galactic, new X-ray PN candidates}
Sa 3-128 & 007.8-03.8 & J181747.4-240239 & 1.3$^c$ & 463 & 4 & 1.82$\pm$0.33 & +0.90 & -0.16 & \nodata & N & P & N & \nodata \\
WeBo 1 & 135.6+01.0 & J024014.2+610916 & 1.1 & 32 & 14 & 0.28$\pm$0.20 & +0.89 & +0.43 & \nodata & N & P & N & \nodata \\
\cutinhead{Galactic, uncertain / marginal / other}
M 3-50 & 357.1-06.1 & J180405.4-342835 & 4.0$^c$ & 52 & 5 & 0.23$\pm$0.10 & +0.80 & -0.09 & \nodata & N & P & U & \nodata \\
K 3-35 & 056.0+02.0 & J192743.9+213005 & 1.7$^c$ & 36 & 2 & 0.26$\pm$0.18 & +0.32 & +0.76 & \nodata & Y & P & U & 17,18 \\
M 1-38 & 002.4-03.7 & J180605.6-284025 & 4.3 & 6 & 1 & 3.28$\pm$2.45 & +1.00 & +0.93 & \nodata & N & P & M & \nodata \\
PHR J1437-5949 & 315.9+00.3 & J143752.8-594918 & 7.0$^c$ & 6 & 1 & 0.76$\pm$0.54 & +0.52 & -0.98 & \nodata & N & P & M & \nodata \\
JaSt 16 & 358.6+00.7 & J173921.7-294201 & 19.4$^c$ & 33 & 3 & 34.57$\pm$7.51 & +0.49 & +0.93 & 31 & Y & - & R & \nodata \\
\cutinhead{Magellanic Clouds}
SMP SMC 22 & \nodata & J005837.1-713548 & 0.2$^c$ & 36283 & 5 & 28.73$\pm$0.90 & -0.69 & -0.75 & \nodata & N & P (SSS) & K$^e$ & 14,19 \\
SMP LMC 21 & \nodata & J050451.5-683910 & 3.3$^c$ & 4050 & 2 & 5.32$\pm$0.40 & -0.63 & -0.75 & \nodata & N & P (SSS) & K & 15 \\
SMP LMC 29 & \nodata & J050803.4-684016 & 0.6$^c$ & 691 & 2 & 1.49$\pm$0.22 & -0.64 & -0.72 & \nodata & N & P (SSS) & K & 16 \\
SMP SMC 25 & \nodata & J005940.7-713816 & 2.2$^c$ & 15 & 5 & 0.12$\pm$0.13 & -0.67 & -0.75 & \nodata & Y & P (SSS) & O$^d$ & 14,19 \\
rp1049 & \nodata & J052923.2-671321 & 0.1$^c$ & 439 & 2 & 1.49$\pm$0.41 & -0.70 & -0.73 & \nodata & Y & P (SSS) & A$^f$ & 20,21 \\
M7 & \nodata & J012141.5-732050 & 4.6$^c$ & 44 & 2 & 2.12$\pm$0.70 & +0.75 & +0.31 & \nodata & N & P (hard) & U & \nodata \\
rp660 & \nodata & J052152.1-694321 & 3.3$^c$ & 76 & 6 & 1.41$\pm$0.42 & +0.77 & +0.38 & \nodata & N & P (hard) & U & \nodata \\
rp399 & \nodata & J052427.2-702229 & 5.5$^c$ & 9 & 4 & 0.25$\pm$0.23 & -0.17 & -0.29 & \nodata & N & P & M & \nodata
\enddata
\tablecomments{Sep. gives the offset from the CSPN, or from the nebular centre ($^c$) if HASH lists no CSPN position.
ML is \texttt{STACK\_DET\_ML}, and $N$ counts the contributing observations. EP\_FLUX is the 0.2--12\kev{} catalogue flux
($\Gamma=1.7$ conversion). Ext. gives the catalogue extent.
Tgt marks PNe targeted in at least one observation, using the definition in Section~\ref{sec:data}.
Type D denotes diffuse or hot-bubble emission, P denotes point-like emission and SSS denotes supersoft emission (from the literature
for known sources). The class codes K, N, M, U, O and R denote previously identified XPNe, new candidates, marginal
detections, uncertain associations, other objects (symbiotic star), and rejected matches, respectively.
A denotes the previously reported association of rp1049 with a supersoft source. The U sources near M\,3-50 and K\,3-35
are excluded from the PN detection statistics. $^d$SMP\,SMC\,25 was previously detected with \xmm{} but has been reclassified as a symbiotic
star; its present match is weak. $^e$The PN nature of SMP\,SMC\,22 has been questioned, without a definitive
reclassification \citep{Hajduk2023SMC25}. $^f$rp1049 is SMP\,LMC\,69; its association with RX\,J0529.4$-$6713
was reported by \citet{Crawford2010SNR}.
$^g$Also detected in observations that did not target it; counted in both groups.
References: (1) \citet{Kastner2000}; (2) \citet{Guerrero2001}; (3) \citet{ngc7009xray}; (4) \citet{MontezHFG1DS1LOTR5}; (5) \citet{ic418ngc2392ngc6826};
(6) \citet{Guerrero2019}; (7) \citet{Chu2001}; (8) \citet{ngc5189xray}; (9) \citet{Ruiz2011}; (10) \citet{a30Xray}; (11) \citet{Toal2015};
(12) \citet{gruendl2006ngc7026}; (13) \citet{Hb5XMMNewton}; (14) \citet{Mereghetti2010}; (15) \citet{MaitraHaberl2021}; (16) \citet{Kahabka2008}; (17) \citet{Montez2010Thesis}; (18) \citet{Blanco2014K335}; (19) \citet{Hajduk2023SMC25}; (20) \citet{ReidParker2006Catalogue};
(21) \citet{Crawford2010SNR}.}
\end{deluxetable*}
\setlength{\tabcolsep}{6pt}

\begin{deluxetable*}{llrrrlrrcl}[!htbp]
\tabletypesize{\scriptsize}
\tablecaption{3$\sigma$ APEC upper limits for covered, undetected Galactic PNe (excerpt)\label{tab:ul}}
\tablehead{
\colhead{PN} & \colhead{PN G} & \colhead{$D_{\rm maj}$} & \colhead{Offset} & \colhead{Exp.} & \colhead{ObsID} &
\colhead{UL$_{\rm APEC}$} & \colhead{$d$} & \colhead{$L_{\rm X}^{\rm obs}$ limit} & \colhead{Flag} \\
\colhead{} & \colhead{} & \colhead{($''$)} & \colhead{($'$)} & \colhead{(ks)} & \colhead{} &
\colhead{($10^{-15}$\,\ergs)} & \colhead{(kpc)} & \colhead{(erg\,s$^{-1}$)} & \colhead{}
}
\startdata
JaSt 27 & 000.0+01.3 & 5 & 3.9 & 33.5 & 0764191301 & 2.4 & 8.0$^b$ & $1.8\times10^{31}$ & clean \\
JaSt 67 & 000.0-00.9 & 2 & 9.1 & 26.8 & 0801681201 & 3.7 & 8.0$^b$ & $2.8\times10^{31}$ & clean \\
JaSt 69 & 000.0-01.0 & 14 & 10.4 & 25.0 & 0801681801 & 5.9 & 8.0$^b$ & $4.5\times10^{31}$ & clean \\
JaSt 71 & 000.0-01.2 & 5 & 11.0 & 24.5 & 0801681301 & 5.1 & 8.0$^b$ & $3.9\times10^{31}$ & clean \\
JaSt 83 & 000.0-01.8a & 3 & 5.9 & 21.8 & 0801683601 & 2.3 & 8.0$^b$ & $1.8\times10^{31}$ & clean \\
MPA J1754-2957 & 000.0-02.1 & 16 & 7.3 & 5.0 & 0085580501 & 8.4 & 8.0$^b$ & $6.4\times10^{31}$ & clean \\
Al 2-J & 000.1+02.6 & 10 & 8.6 & 18.8 & 0784100401 & 2.1 & 8.0$^b$ & $1.6\times10^{31}$ & clean \\
MGE 000.1495-01.0708 & 000.1-01.0 & 14 & 11.7 & 25.0 & 0801681801 & 4.1 & 8.0$^b$ & $3.2\times10^{31}$ & clean \\
M 3-43 & 000.1-01.1 & 4 & 11.8 & 24.7 & 0801681401 & 5.0 & 8.6$^s$ & $4.5\times10^{31}$ & clean \\
JaSt 85 & 000.1-01.7 & 17 & 8.4 & 21.8 & 0801683601 & 4.1 & 8.0$^b$ & $3.2\times10^{31}$ & clean
\enddata
\tablecomments{Offset (the aim-point offset of the PN) and Exp.\ refer to the listed ObsID, which provides the adopted limit;
Exp.\ is the filtered pn exposure.
UL$_{\rm APEC}$ is the observed 0.2--2\kev{} flux upper limit for a solar-abundance plasma with $kT=0.1$\kev{} and
$N_{\rm H}=10^{21}$\,cm$^{-2}$. Distances come from Gaia ($^g$), \citet{StanghelliniHaywood2010} ($^s$) or the 8\,kpc
bulge assumption ($^b$); $L_{\rm X}^{\rm obs}$ is the corresponding observed luminosity limit.
The machine-readable version lists all 235 covered Galactic PNe without accepted counterparts. Its \texttt{flag} column marks
the 157 PNe with limits (\texttt{clean}) and the positions without an adopted limit (\texttt{flux\_return}, \texttt{no\_data}, \texttt{not\_queried}
and \texttt{confused}); its \texttt{quality\_notes} column flags apertures that contain catalogued sources or are partly
exposed, and nebulae larger than $60''$.
Table~\ref{tab:ul} is published in its entirety in the machine-readable format.
A portion is shown here for guidance regarding its form and content.}
\end{deluxetable*}

\subsection{Known Galactic X-ray PNe (K)}

The EPIC fields cover 14 of the 41 Galactic XPNe compiled by \citet{Yuan2026IC1297}.
Here we recovered 12 (Table~\ref{tab:det}), as the X-ray source at K\,1-16 is confused with the bright quasar E1821+643 \citep{K116}, and NGC\,6853 lies $14'$ from the aim point.
\subsubsection{\texorpdfstring{BD+30$^\circ$3639}{BD+30 3639}} \label{sec:bd30}

\begin{figure*}[!htbp]
\centering
\includegraphics[width=0.95\textwidth]{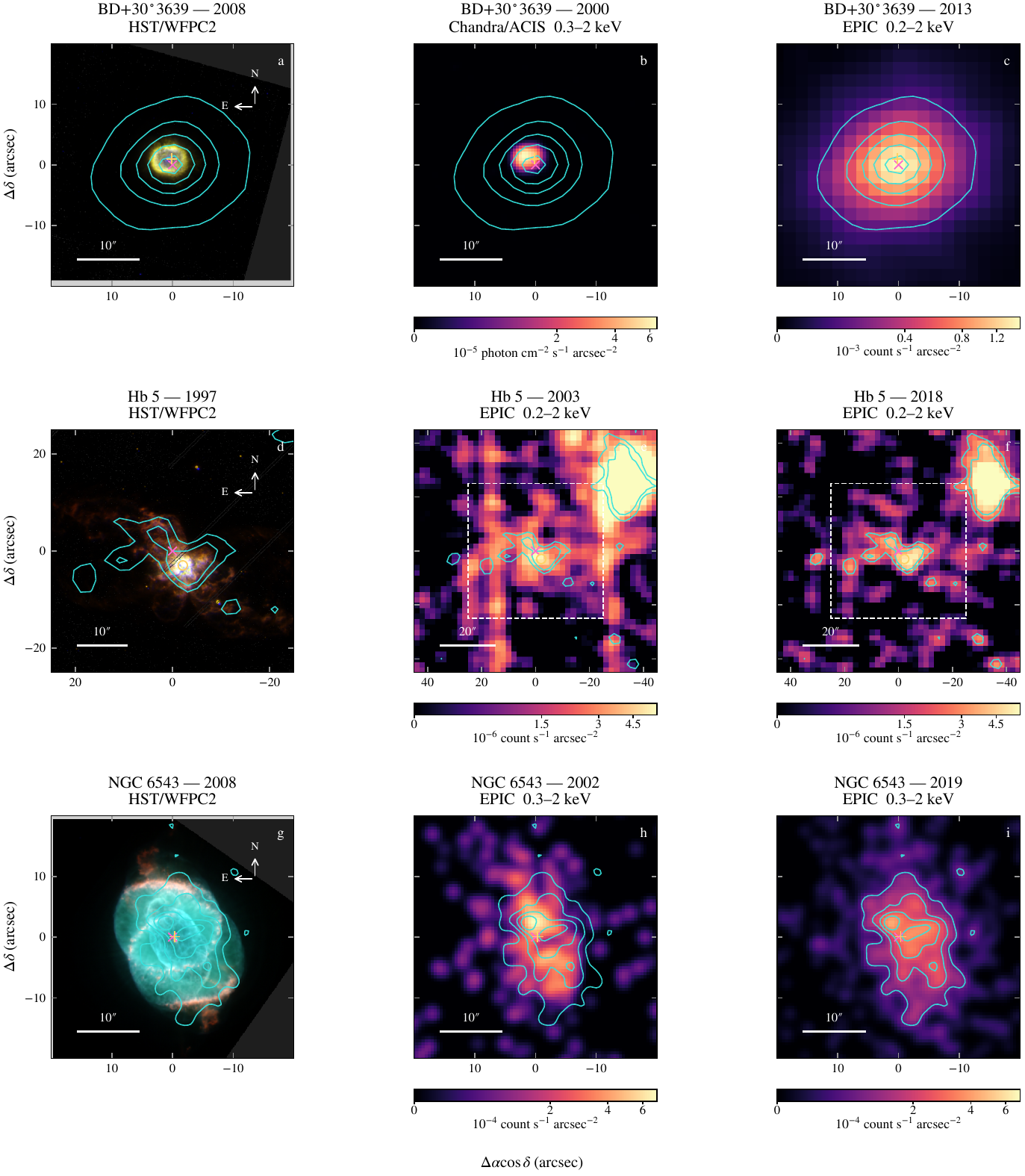}
\caption{HST colour images and two X-ray epochs; the ACIS image uses ObsID~587 \citep{Kastner2000}.
X-ray images are exposure corrected and background subtracted, with Gaussian smoothing of
$0.5''$ for ACIS, $2''$ for the BD+30$^\circ$3639 and Hb\,5 EPIC images, and $1''$ for NGC\,6543.
The corresponding pixel sizes are $0.492''$, $2''$ and $0.5''$.
Cyan contours from the later EPIC epoch are repeated across each row: 10, 30, 50, 70 and 90\% of the peak for
BD+30$^\circ$3639; 20, 40, 60 and 80\% for NGC\,6543; and the background mean plus 3 and 5 background pixel standard deviations for Hb\,5.
Colourbars give X-ray surface brightness with an asinh stretch; each EPIC pair shares an intensity scale.
Dashed boxes mark the Hb\,5 HST field.
HST red/green/blue channels are F658N/F656N/F502N; grey areas lack coverage.
Crosses mark \cat{} positions, plus signs HASH CSPNe and circles the Hb\,5 nebular centre.}
\label{fig:unrepimg}
\label{fig:ngc6543images}
\end{figure*}

\begin{figure*}[!htbp]
\centering
\includegraphics[width=\textwidth]{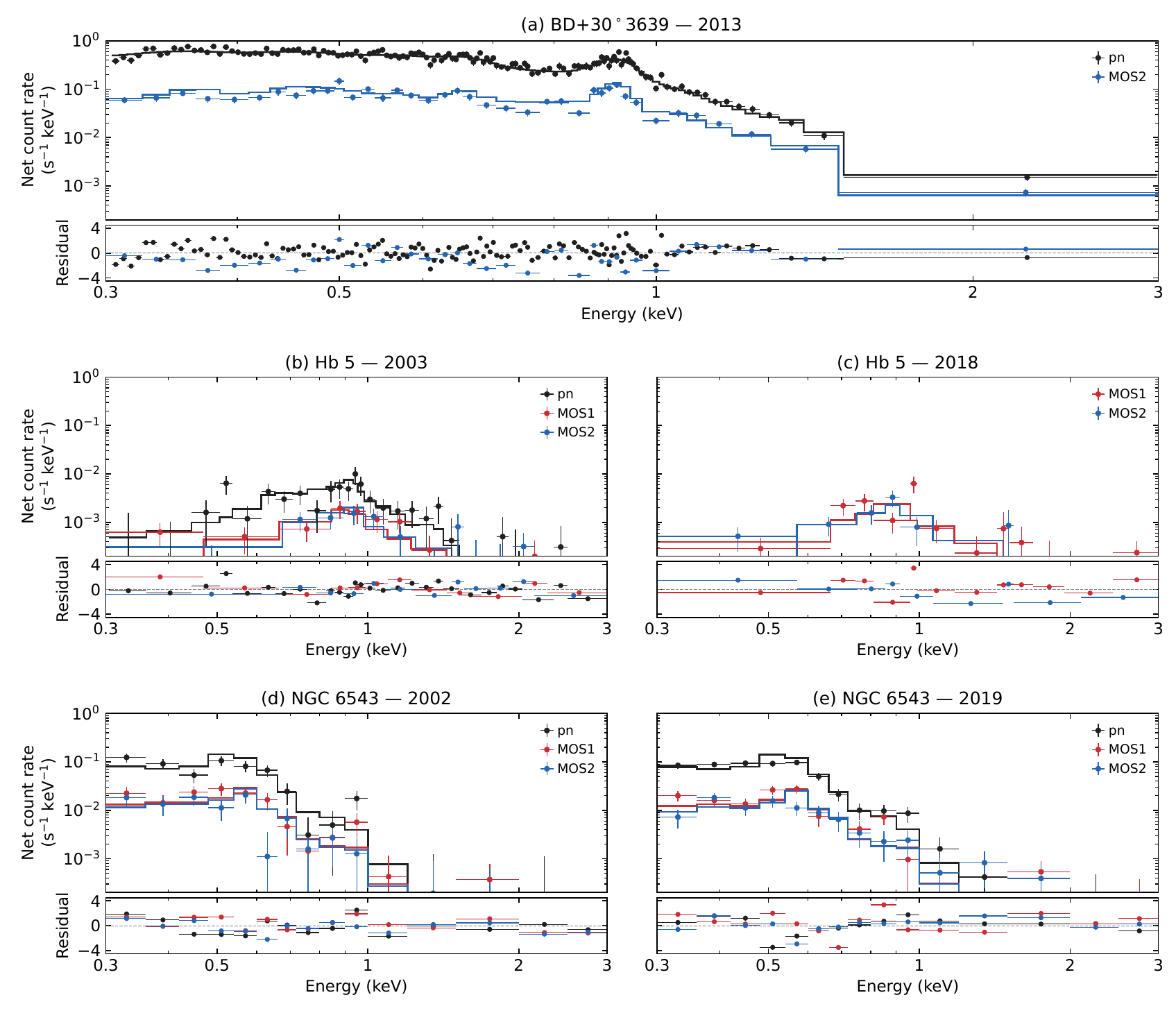}
\caption{EPIC spectra with response-folded models: (a) BD+30$^\circ$3639 with two-temperature \texttt{vapec};
(b,c) Hb\,5 with the joint \texttt{vapec} model; (d,e) NGC\,6543 with APEC.
Black, red and blue denote pn, MOS1 and MOS2. Display bins contain at least 35 source-region counts for
BD+30$^\circ$3639 and eight for Hb\,5. Lower panels show signed Poisson-deviance residuals.}
\label{fig:knownspec}
\label{fig:bd30spec}
\label{fig:hb5spec}
\label{fig:ngc6543spec}
\end{figure*}

BD+30$^\circ$3639 lies $7.1'$ from the aim point of a 2013 observation of the X-ray pulsator CXO\,J193437.8+302524 (ObsID 0723570401; \citealt{Israel2016}).
The X-ray source coincides with the nebula, which is unresolved at this off-axis angle (Figure~\ref{fig:unrepimg}).
The PN falls on an inactive MOS1 CCD, and the pn and MOS2 spectra contain about 10\,000 net counts.
A solar-abundance plasma fails ($W=2439$ for 546 degrees of freedom).
With C, N, O, Ne and Fe free, a single-temperature fit gives $W/\mathrm{dof}=658.4/541$, $N_{\rm H}=(1.70^{+0.14}_{-0.21})\times10^{21}$\,cm$^{-2}$ and $kT=0.224^{+0.010}_{-0.006}$\kev{}.
A second temperature improves the fit ($W/\mathrm{dof}=637.8/539$, $\Delta{\rm BIC}=-7.9$), with $kT=0.199\pm0.009$ and $0.60^{+0.10}_{-0.08}$\kev{} and $N_{\rm H}=(1.77\pm0.20)\times10^{21}$\,cm$^{-2}$ (Figure~\ref{fig:bd30spec}a).
Both models give an observed 0.3--2\kev{} flux of $7.3\times10^{-13}$\,\ergs{}.
The C/O ratio is $92\pm15$ and $75^{+15}_{-13}$ times solar for the one- and two-temperature models, respectively.
These values are similar to earlier CCD results \citep{maness2003,Murashima2006} but exceed the \chandra{} grating value of 15--45 \citep{Yu2009}; CCD fits of this plasma are sensitive to its temperature structure and absorption \citep{Murashima2006}.

\subsubsection{\texorpdfstring{Hb\,5}{Hb 5}} \label{sec:hb5}

Hb\,5 lies in two observations of the Mouse pulsar wind nebula and its pulsar PSR\,J1747$-$2958: in 2003 (0152920101), analysed by \citet{Hb5XMMNewton}, and in 2018 (0804250301), $10.2'$ from the aim point.
In 2018 the pn small window excludes the PN, and MOS1 and MOS2 give about 46 and 27 net counts at 0.3--2\kev{} (Figure~\ref{fig:hb5spec}b,c).
The 2018 image shows a faint source at the PN; the brighter source to the northwest lies outside the nebula (Figure~\ref{fig:unrepimg}).
Following \citet{Hb5XMMNewton}, we fix $N_{\rm H}=6\times10^{21}$\,cm$^{-2}$ and use solar abundances \citep{AndersGrevesse1989} except for Ne.
The 2003 spectra give $kT=0.223^{+0.030}_{-0.025}$\kev{} and an observed 0.2--2\kev{} flux of $8.4\times10^{-15}$\,\ergs{}.
In a joint fit, the 2018-to-2003 normalisation ratio is $1.11^{+0.19}_{-0.17}$, consistent with a constant flux over 15 years.

\subsubsection{\texorpdfstring{NGC\,6543}{NGC 6543}} \label{sec:ngc6543}

NGC\,6543 is detected in all three pointings at NGC\,6552 (ObsIDs~0112310401, 0112310801 and 0852180901;
Figure~\ref{fig:ngc6543images}).
\citet[Section~7.2.3]{Montez2010Thesis} fitted the 2002 observation (0112310801) with
\texttt{wabs}$\times$\texttt{mekal} and free absorption, obtaining $kT\simeq0.086$\kev{},
$N_{\rm H}=1.1\times10^{21}$\,cm$^{-2}$ and an observed 0.3--3\kev{} flux of
$9.5\times10^{-14}$\,\ergs{}.
In the 2019 observation (0852180901), the PN lies $8.26'$ from the aim point (Figure~\ref{fig:unrepimg}).

Both epochs use $25''$ source apertures, $55''$--$100''$ background annuli and identical $25''$ masks around nearby sources.
The re-extracted spectra contain about 216 and 553 net counts at 0.3--2\kev{} in 2002 and 2019, respectively.
The 0.3--3\kev{} fits fix $N_{\rm H}=4.1\times10^{20}$\,cm$^{-2}$ to the extinction-derived value
adopted by \citet{Guerrero2015NGC6543}.

The fitted temperatures are 0.148 and 0.150\kev{}, and the observed 0.3--3\kev{} fluxes are $1.07\times10^{-13}$ and $1.01\times10^{-13}$\,\ergs{} in 2002 and 2019, respectively (Figure~\ref{fig:ngc6543spec}d,e), for a 2019-to-2002 flux ratio of 0.94.
Neither temperature nor observed flux changes significantly over 16.8 years.
Allowing both temperature and normalisation to differ between epochs improves $W$ by only 0.52 for two additional parameters.
The 2019 image peak is 0.61 times the 2002 value.
Simulations of a constant source with each epoch's responses, PSFs, exposure and background give $p=0.16$; because the shallower 2002 image inflates its peak more,
a ratio near 0.8 is expected even without change.
A real change is also unlikely because the 16.8\,yr time period between observations is less than 2\% of the inner rim kinematic age, $1040\pm260$\,yr \citep{Reed1999}.
Note that \chandra{} imaging isolated a point-source at the central star, which contributed $\approx$100 of the $\approx$1950 \chandra{} counts \citep{Guerrero2001}, i.e., $\approx$5\%.
Thus, although EPIC combines the bubble and central-star emission resolved by \chandra{} \citep{Chu2001}, the point-source contribution is too small to account for a 40\% drop in the image peak between the two epochs.

\subsection{New Galactic candidates (N)} \label{sec:candidates}
\begin{figure*}[t]
\centering
\includegraphics[width=\textwidth]{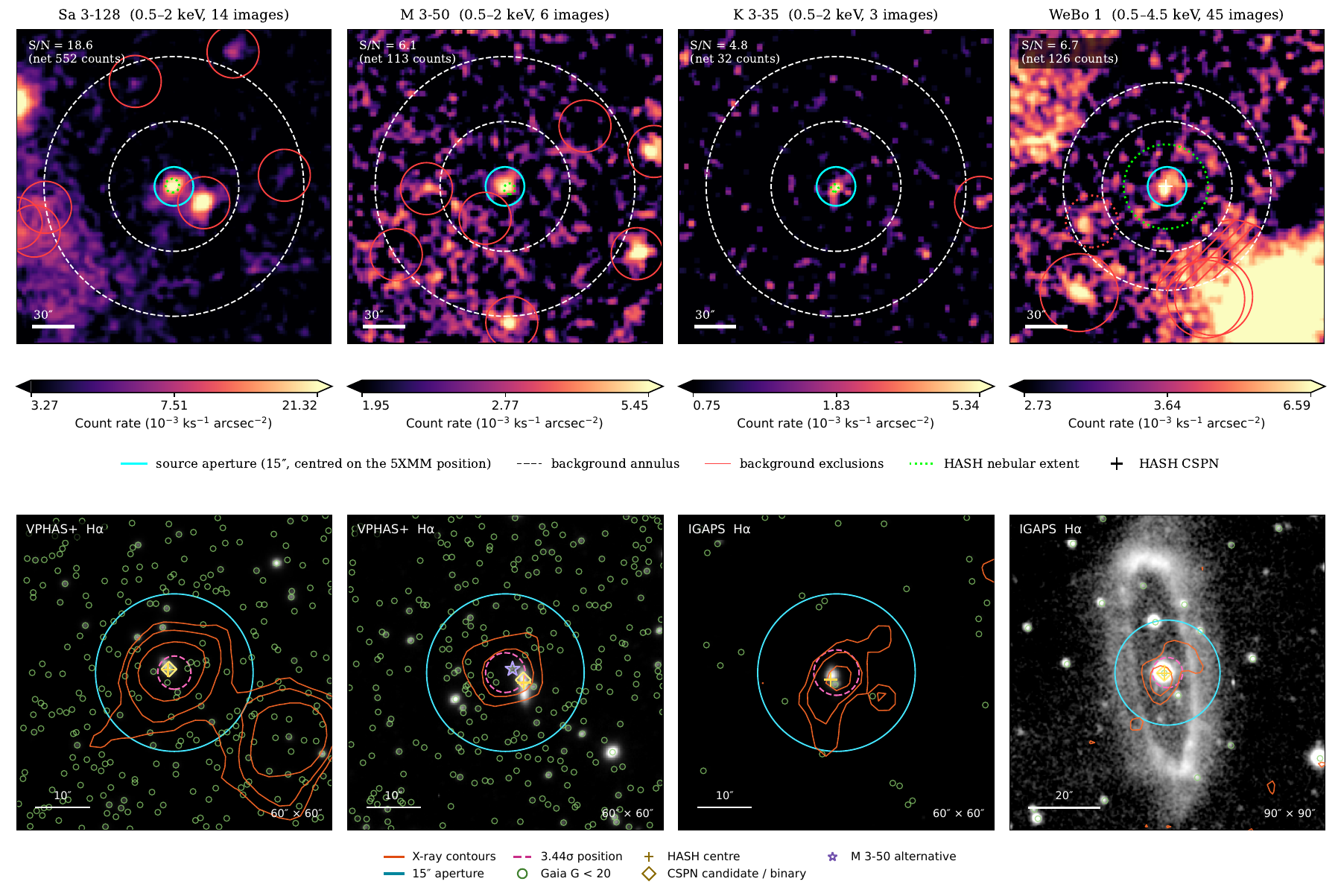}
\caption{EPIC (top) and H$\alpha$ (bottom) images of Sa\,3-128, M\,3-50, K\,3-35 and WeBo\,1, north up and east left.
The exposure-corrected EPIC stacks span $4'\times4'$ in the labelled bands, with $\sigma=2''$ smoothing and independent \emph{asinh} scales.
Source apertures have $15''$ radii; background annuli span $50''$--$100''$ ($50''$--$80''$ for WeBo\,1), with $20''$ source masks ($30''$ for WeBo\,1).
M\,3-50 uses the 2016 and 2017 observations; K\,3-35 uses the observation with a detection.
The VPHAS+ \citep{Drew2014VPHAS} and IGAPS \citep{Greimel2021IGAPS} H$\alpha$ fields span $60''\times60''$ ($90''\times90''$ for WeBo\,1).
Orange contours mark the X-ray background mean plus 3, 5 and 10 background pixel standard deviations.
The purple star marks Gaia DR3 4042158133621988224 near M\,3-50; other symbols follow the legends.}
\label{fig:stacks}
\end{figure*}

Sa\,3-128 and WeBo\,1 have point-like central counterparts and harder X-ray colours than known hot bubbles
(HR1$\approx0.9$, compared with $-0.2$ to 0.15 for the hot bubbles in Table~\ref{tab:det}).
Figure~\ref{fig:stacks} shows their X-ray and H$\alpha$ images with the extraction regions, and Table~\ref{tab:obs} lists the observations.

\begin{deluxetable*}{llcllrcc}[!htbp]
\tabletypesize{\footnotesize}
\tablecaption{EPIC observations of the two candidates and the confused M 3-50 and K 3-35 fields\label{tab:obs}}
\tablehead{
\colhead{PN} & \colhead{ObsID} & \colhead{Date} & \colhead{Pointing target} & \colhead{Offset} & \colhead{pn exp.} & \colhead{Used} & \colhead{Note}\\
\colhead{} & \colhead{} & \colhead{} & \colhead{} & \colhead{($'$)} & \colhead{(ks)} & \colhead{} & \colhead{}
}
\startdata
Sa 3-128 & 0304220401 & 2006-03-19 & AX J1817.6$-$2401 & 2.7 & 4.6 & MOS & pn small window excludes PN \\
         & 0671170101 & 2012-03-12 & G7.7$-$3.7 & 5.6 & 9.9 & pn+MOS & flare-dominated (threshold 2\,c/s) \\
         & 0803830201 & 2018-04-11 & MACHO 311.37557.169 & 13.7 & 6.6 & no & 12 pn net counts \\
         & 0840940101 & 2020-03-12 & G7.7$-$3.7 & 6.9 & 72.0 & pn+MOS2 & reference epoch \\
M 3-50   & 0741620101 & 2015-03-06 & 1RXS J180408.9$-$342058 & 9.0 & \nodata & no & readout streak of the LMXB \\
         & 0741620201 & 2015-04-02 & 1RXS J180408.9$-$342058 & 9.1 & \nodata & no & readout streak of the LMXB \\
         & 0770380301 & 2015-09-26 & 1RXS J180408.9$-$342058 & 6.4 & 22.7 & pn+MOS2 & \\
         & 0781760101 & 2016-09-26 & 1RXS J180408.9$-$342058 & 6.4 & 64.2 & pn+MOS2 & reference epoch \\
         & 0804910101 & 2017-10-13 & 1RXS J180408.9$-$342058 & 6.6 & 57.6 & pn+MOS2 & \\
K 3-35   & 0300880101 & 2005-05-13 & K3-35 & 1.7 & 5.0 & pn+MOS & not detected \\
         & 0300880301 & 2005-09-24 & K3-35 & 1.7 & 15.0 & pn+MOS & reference epoch \\
WeBo 1   & 15 ObsIDs  & 2002--2023 & LS I +61 303 & 4.6--5.6 & 3--39 & 17 spectra & pn small window excludes PN in 6 \\
\enddata
\tablecomments{Offset is the aim-point offset of the PN. Exposures are catalogue pn on-times before flare filtering.
MOS1 is unavailable at M\,3-50.
The 15 WeBo\,1 observations are 0112430101, 0112430102, 0112430103, 0112430201, 0112430401,
0207260101, 0505980801, 0505980901, 0505981001, 0505981101,
0505981201, 0505981301, 0505981401, 0795711501, 0915390301.}
\end{deluxetable*}

\subsubsection{\texorpdfstring{Sa\,3-128}{Sa 3-128}} \label{sec:sa3128}

Sa\,3-128 is a compact ($10.7''$) PN with stellar (S, unresolved) HASH morphology projected along the direction of the Galactic Bulge.
Its HASH spectra obtained in 2008 and 2017 show a nebular emission-line spectrum without broad Raman-scattered O\,\textsc{vi} bands or cool-giant molecular bands.
Furthermore, it lies at the edge of the PN region in [O\,\textsc{iii}] diagnostic diagrams \citep{GutierrezMoreno1995}, away from the region occupied mainly by symbiotic stars, supporting its PN classification.

An X-ray source is found $1.22''$ off from the Gaia entry ($G=17.15$) coincident with the CSPN candidate of \citet{GonzalezSantamaria2021} at the nebular centre of Sa\,3-128.
In this crowded bulge field, however, three other Gaia entries lie within the $3.17''$ positional uncertainty.
The detection of the X-ray source is very robust (\texttt{STACK\_DET\_ML}$=463$).
The source is detected in all four observations (Table~\ref{tab:obs}); the 2018 observation adds only about 12 net pn counts and is not used in the fits below.
The 2006 MOS data were previously listed as non-detection \citep[Table~3.7 and Appendix~A]{RuizFernandez2014Thesis}.

Nine spectra from 2006 (0304220401; MOS1 and MOS2), 2012 (0671170101; pn and two exposures of each MOS camera)
and 2020 (0840940101; pn and MOS2) contain about 560 net counts
at 0.3--7\kev{}. We use a $15''$ source aperture at the \cat{} position and a masked $50''$--$100''$ background annulus
(Figure~\ref{fig:stacks}). The 2012 observation is flare-dominated and requires a 2\,cts\,s$^{-1}$ threshold.

\begin{figure*}[!htbp]
\centering
\includegraphics[width=\textwidth]{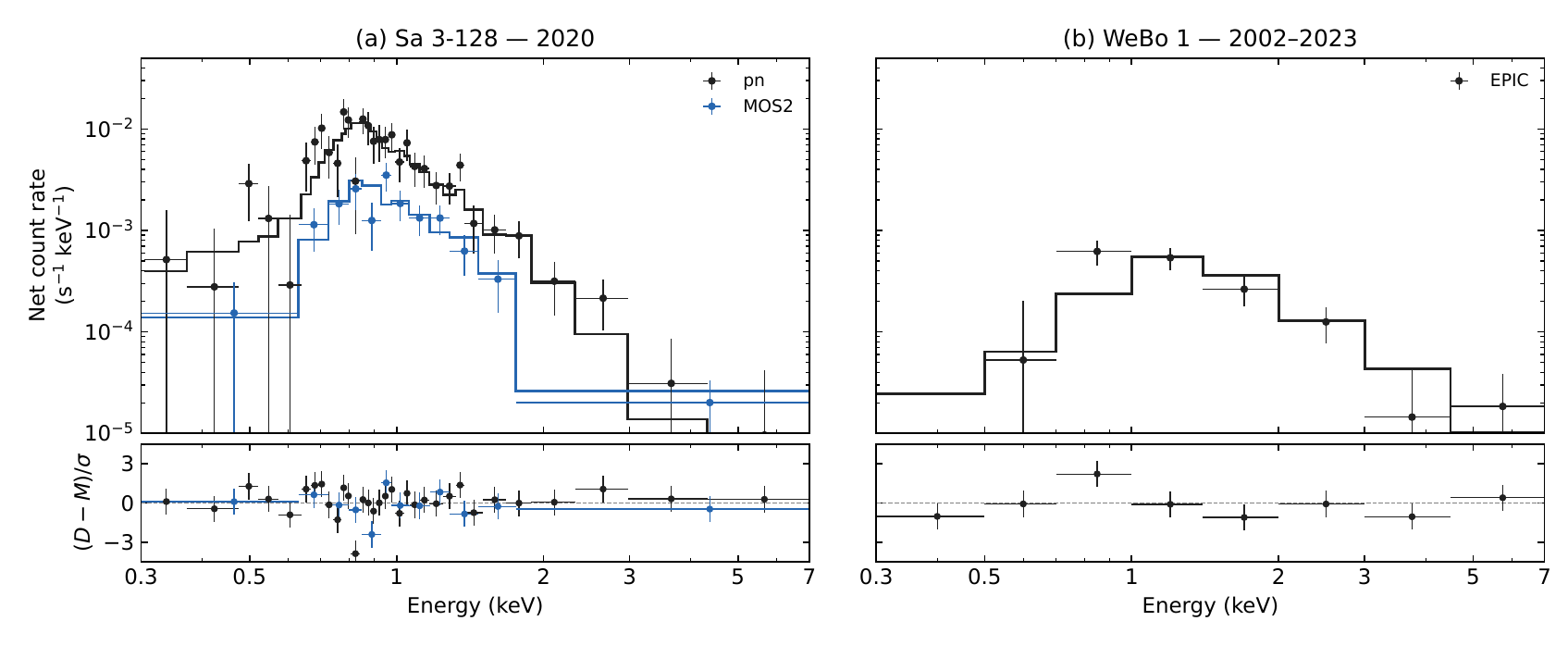}
\caption{Background-subtracted candidate spectra with response-folded 1T APEC models.
(a) Sa\,3-128: 2020 pn (black) and MOS2 (blue), using the joint 2006--2020 fit.
(b) WeBo\,1: spectra and model predictions summed over the fitted observations.
Lower panels show residuals divided by the propagated count uncertainties.}
\label{fig:candidatespec}
\label{fig:sa}
\label{fig:webospec}
\end{figure*}

An absorbed single-temperature plasma gives $W=740.8$ for 746 degrees of freedom, $N_{\rm H}=(0.67\pm0.07)\times10^{22}$\,cm$^{-2}$
and $kT=0.63^{+0.06}_{-0.07}$\kev{} ($7\times10^6$\,K) (Figure~\ref{fig:sa}a).
A cooler solution at 0.30--0.45\kev{} is disfavoured by $\Delta W\approx5$.
Neither a second temperature ($\Delta{\rm BIC}=+7.5$) nor free C, N, O and Ne abundances ($\Delta{\rm BIC}=+20.9$)
is warranted, and a blackbody fits worse by $\Delta W=24.4$.
An absorbed power law gives a steep photon index, $\Gamma=7.30^{+0.87}_{-0.77}$, with
$N_{\rm H}=1.21\times10^{22}$\,cm$^{-2}$ and $W/\mathrm{dof}=751.6/746$.
The thermal model is favoured by $\Delta W=\Delta\mathrm{BIC}=10.8$ over this simple background-AGN model.

For the 2020 reference observation (0840940101), the 1T APEC model gives observed and absorption-corrected
0.2--2\kev{} fluxes of $1.33\times10^{-14}$ and $6.8\times10^{-14}$\,\ergs{}, respectively.
At an assumed 8\,kpc, the absorption-corrected luminosity is about $5\times10^{32}$\,erg\,s$^{-1}$.
Relative to 2020, the 2006 and
2012 normalisations are 1.04 and 1.12, respectively (uncertainties of 15--30\%), consistent with no change over 14 years.
Constant-rate $\chi^2$ tests of the available PPS light curves, rebinned to approximately 1\,ks, also show no significant
within-observation variability.

The absorption along the line of sight of Sa\,3-128 is estimated to be $E(B-V)=0.79$ \citep{Schlafly2011} and $E(B-V)=0.92$ \citep{Schlegel1998}, which correspond to $N_{\rm H}\approx(0.55$--$0.63)\times10^{22}$\,cm$^{-2}$
for $N_{\rm H}/A_V=2.2\times10^{21}$\,cm$^{-2}$\,mag$^{-1}$ \citep{Guver2009}.
Therefore, the 1T APEC absorption agrees with the total Galactic column, implying that the absorption is predominantly interstellar.
This column density places the source behind most of the Galactic dust along this line of sight and argues against a nearby foreground star.

\subsubsection{\texorpdfstring{WeBo\,1}{WeBo 1}} \label{sec:webo1}

WeBo\,1 has an extreme ring-like morphology, similar to SuWt~3 \citep{Exter2010SuWt2} and PHR~J1818$-$1526 \citep{Frew2014SHS}.
The central barium giant of WeBo\,1 is chromospherically active, with a probable 4.7-day rotation period \citep{Bond2003}, whereas ultraviolet photometry reveals a hot companion \citep{Siegel2012WeBo1}.

WeBo\,1 lies $4.6'$--$5.6'$ from the aim point in 15 observations of LS\,I\,+61\,303 (Table~\ref{tab:obs}).
The \cat{} stack detects an X-ray source with \texttt{STACK\_DET\_ML}$=32$ at $0.9''$ from the binary central star ($G=13.80$), which is thus strongly favoured as the optical counterpart.
The X-ray source is detected in 14 observations, although only 3 of the 15 individual PPS source lists contain a detection.
Earlier \xmm{} observations \citep{RuizFernandez2014Thesis} and the Swift/XRT data analysed by \citet{Siegel2012WeBo1} did not report a detection.

The 17 spectra, extracted using the regions and masks in Figure~\ref{fig:stacks}, contain about 79 net counts at 0.3--2\kev{}.
The 1T APEC fit gives $N_{\rm H}=(0.78^{+0.61}_{-0.29})\times10^{22}$\,cm$^{-2}$,
$kT=1.95^{+0.77}_{-0.65}$\kev{} and $W/\mathrm{dof}=402.4/333$ (Figure~\ref{fig:webospec}b).
For the reference observation (0915390301), the observed and absorption-corrected 0.2--2\kev{} fluxes are
$8.9\times10^{-16}$ and $3.3\times10^{-15}$\,\ergs{}, respectively.
The epoch normalisations (allowed range 0.1--10 relative to the reference observation) are poorly constrained.

The geometric distance to the central star of WeBo\,1 is $1.50^{+0.04}_{-0.05}$\,kpc \citep{BailerJones2021}.
At this distance, the corrected catalogue flux of $\approx1.8\times10^{-15}$\,\ergs{} gives $L_{\rm X}\approx5\times10^{29}$\,erg\,s$^{-1}$.
Its hardness and luminosity are typical of coronae in spun-up giant companions such as LoTr\,5 \citep{MontezHFG1DS1LOTR5}.

\subsection{Confused, marginal and rejected Galactic matches (U, M, R)}
\label{sec:m350}

There is an X-ray source with about 130 net counts at $3.68''$ near the location of the proposed CSPN of M\,3-50 \citep{GonzalezSantamaria2021}.
However, a bright Gaia star lies only $1.52''$ from the stacked X-ray position, which is thus preferred as the optical counterpart.
The X-ray spectrum can be described both by a weakly absorbed $\sim1$\kev{} plasma
and a cooler, more absorbed solution.
The weakly absorbed 1T solution gives an observed 0.2--2\kev{} flux of
$2.7\times10^{-15}$\,\ergs{} at the 2016 reference epoch.
At the distance of 1.8 kpc derived from the parallax of the Gaia star of $0.565\pm0.059$\,mas, it implies $L_{\rm X}^{\rm obs}\sim10^{30}$\,erg\,s$^{-1}$.

\label{sec:k335}
There is an X-ray source with about 25 net counts near K\,3-35 in the 15\,ks observation.
Its observed 0.2--2\kev{} flux is $2.4\times10^{-15}$\,\ergs{}.
\citet[p.~124]{Montez2010Thesis} suggested a field-star origin, a Gaia source $2.3''$ from the stacked X-ray position identified in near-IR $K_s$ imaging projected on the southwestern lobe of K\,3-35 \citep{Blanco2014K335}.
Its Gaia DR3 proper motion, $(\mu_{\alpha*},\mu_\delta)=(-2.84\pm0.09,-3.96\pm0.10)$\,mas\,yr$^{-1}$, moves it by only $\approx0.05''$ between the 2005 \xmm{} observation and the Gaia epoch (2016.0), so its $2.3''$ offset from the X-ray source is not an epoch effect.
On the other hand, the detection of the obscured core of K\,3-35 only in $K_s$ and longer IR wavelengths suggests high levels of obscuration towards its central star.

\textit{Marginal and rejected matches (M, R).}

The matches to M\,1-38 (\texttt{STACK\_DET\_ML}$=6.1$, $13'$ from the aim point) and PHR\,J1437$-$5949
(\texttt{STACK\_DET\_ML}$=6.3$, $7''$ from the centre of a $103''$ nebula with no known CSPN) are marginal.
We reject the match to JaSt\,16, a $31''$ extended source $19''$ from
the PN with \texttt{SUM\_FLAG}$=4$.

\subsection{Magellanic Cloud matches}
The 391 covered HASH entries yield eight positional matches
(Table~\ref{tab:det}; Figure~\ref{fig:sky}). SMP\,SMC\,22, SMP\,LMC\,21 and SMP\,LMC\,29 were previously identified
as X-ray PNe \citep{Mereghetti2010,MaitraHaberl2021,Kahabka2008}. The PN classification of SMP\,SMC\,22 remains
disputed \citep{Hajduk2023SMC25}. The supersoft match rp1049, also known as SMP\,LMC\,69
\citep{ReidParker2006Catalogue}, was already associated with RX\,J0529.4$-$6713 \citep{Crawford2010SNR}.

SMP\,SMC\,25 is a known supersoft X-ray source \citep{Mereghetti2010} reclassified as a symbiotic star after the
detection of Raman-scattered O\,\textsc{vi} emission \citep{Hajduk2023SMC25}.
The present \cat{} match is weak, with about 51 stacked catalogue counts and single-observation \texttt{EP\_DET\_ML}$<1.8$.
M7 and rp660 have hard X-ray colours and may be unrelated background sources, and the weaker match rp399 has
\texttt{STACK\_DET\_ML}$\simeq9$.

\section{Discussion} \label{sec:discussion}

\subsection{Detection yield and survey depth}

Serendipitous \xmm{} observations of 231 Galactic PNe have detected six of them (2.6\%; 95\% interval 1.0--5.6\%).
This is about five times higher than the eRASS1 detection rate, seven out of 1430 (0.5\%; 95\% interval 0.2--1.0\%; \citealt{Yuan_2025}).
At positions covered by both surveys the EPIC detection upper-limits are about nine times deeper than eRASS1 (Section~\ref{sec:erosita}), but the surveys also differ in sky coverage and source selection.
Indeed, four of the six PNe detected in \cat{} were already known XPNe, whereas five of the seven PNe detected in eRASS1 were already known XPNe.
Therefore, the detection rates for new PN candidates are 0.9\% for \cat{} and 0.14\% for eRASS1.
Meanwhile, the detection rate of \cat{} for targeted PNe, nine out of 23 (39\%; 95\% interval 20--62\%), reflects the efficient target selection criteria.

\label{sec:lxlim}

\begin{figure*}[t]
\centering
\includegraphics[width=\textwidth]{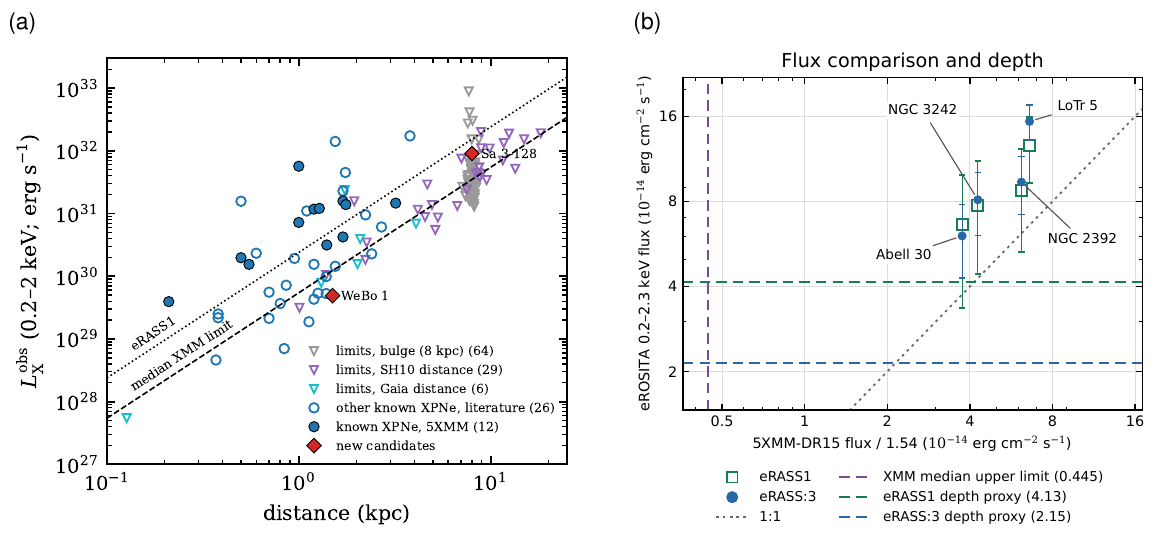}
\caption{(a) Observed X-ray luminosity versus distance. Filled circles show 12 known XPNe recovered in \cat{}, using
0.2--2\kev{} flux estimates $\texttt{EP\_FLUX}/1.54$; open circles show 26 other XPNe with published fluxes in their original bands.
Both use the distances compiled by \citet{Yuan2026IC1297}. Diamonds mark the new candidates.
Triangles are APEC 3$\sigma$ limits at Gaia (cyan), \citet{StanghelliniHaywood2010} (purple) or bulge distances
(grey, 8\,kpc; horizontally offset). Dashed and dotted lines mark the median XMM limit and the eRASS1 threshold \citep{Yuan_2025}.
(b) eROSITA 0.2--2.3\kev{} fluxes versus $\texttt{EP\_FLUX}/1.54$ for the four common detections.
Open squares and filled circles show eRASS1 and eRASS:3; the dotted line marks equality.
The vertical dashed line marks the shared-sample median EPIC-pn 0.2--2\kev{} APEC 3$\sigma$ limit;
horizontal dashed lines mark catalogue-based depths for eRASS1 (green) and eRASS:3 (blue).}
\label{fig:surveycomparison}
\label{fig:lxd}
\label{fig:erosita}
\end{figure*}

For the 99 PNe with adopted distances, the median observed 0.2--2\kev{} luminosity limit is
$3.1\times10^{31}$\,erg\,s$^{-1}$. For bulge PNe at the assumed 8\,kpc, the observed median is
$3.2\times10^{31}$\,erg\,s$^{-1}$, and the absorption correction in the adopted APEC model raises it by a factor of 7.2
to $2.3\times10^{32}$\,erg\,s$^{-1}$. This limit is comparable to the luminosities of the brightest known hot bubbles,
so fainter emission from bulge PNe remains poorly constrained (Figure~\ref{fig:lxd}a).
The two candidates lie near the detection limits at their respective distances, with observed luminosities of
$5\times10^{29}$\,erg\,s$^{-1}$ for WeBo\,1 and $10^{32}$\,erg\,s$^{-1}$ for Sa\,3-128.

\subsection{Comparison with eROSITA} \label{sec:erosita}
\cat{} and eROSITA-DE ($l>180^\circ$) both cover 109 Galactic PNe.
We compare the \cat{} results for these PNe with the eRASS1 main catalogue \citep{2024A&A...682A..34M}, which \citet{Yuan_2025} cross-matched with HASH,
and the cumulative eRASS:3 main catalogue of eROSITA-DE DR2 \citep{RamosCeja2026}.

Both missions detect NGC\,2392, Abell\,30, NGC\,3242 and LoTr\,5, four of the five known XPNe that \citet{Yuan_2025} recovered in eRASS1.
Their eROSITA 0.2--2.3\kev{} flux central values are 1.4--2.3 times the corrected \cat{} estimates, with the largest ratio for LoTr\,5 in eRASS:3 (Figure~\ref{fig:erosita}b).
Since the eRASS1 catalogue converts count rates to fluxes with power-law spectra,
this conversion misrepresents thermal emission \citep{Foster2022}.
Only \xmm{} detects NGC\,5189 and Hb\,5. The emission of NGC\,5189 extends over a $163''$ nebula, and Hb\,5
(\texttt{EP\_FLUX}$=1.8\times10^{-14}$\,\ergs) lies behind strong Galactic-centre absorption in a high-background field.
The confused source near M\,3-50 (\texttt{EP\_FLUX}$=2.3\times10^{-15}$\,\ergs) and the marginal
match PHR\,J1437$-$5949 also appear only in \cat{}; both are fainter than the eROSITA depths estimated below.
No covered PN has an eROSITA-only detection: the two eRASS:3 sources near undetected PNe lie far from the nebular centre
or are identified as an AGN by \cat{}.

We estimate local eROSITA depth from the fifth percentile of catalogue fluxes within $15'$ of PN positions with more than ten
neighbouring sources. The median of these local estimates is $4.1\times10^{-14}$\,\ergs{} for eRASS1 (21 positions) and
$2.2\times10^{-14}$\,\ergs{} for eRASS:3 (53 positions). The median EPIC-pn 0.2--2\kev{} APEC upper limit is
$4.4\times10^{-15}$\,\ergs{} at the 65 shared positions in our upper-limit sample (Figure~\ref{fig:erosita}b).
The EPIC limits are therefore about 9 and 5 times deeper than the eRASS1 and eRASS:3 estimates, respectively.

\subsection{The X-ray emission of the two new candidates}
Both candidates are hotter than classical hot bubbles ($kT\approx0.1$--0.3\kev{}).
Companion coronae or accretion can produce hard CSPN emission
\citep[e.g.,][]{MontezHFG1DS1LOTR5,ChanPlaNS3,Guerrero2019,EstradaDorado2025};
the known active giant in WeBo\,1 provides a plausible coronal source.
At the assumed 8\,kpc (Section~\ref{sec:sa3128}), the absorption-corrected luminosity of Sa\,3-128 is about an order of
magnitude above known coronal CSPN sources and approaches the brightest hot bubbles around [WR] stars \citep{Yuan2026IC1297}.

Absorption in the Galactic plane and bulge suppresses soft hot-bubble emission, whereas emission above 1\kev{} can pass
through columns of order $10^{22}$\,cm$^{-2}$. At large aim-point offsets, the broader PSF also spreads diffuse emission
over the nebular area. Both effects favour hard CSPN X-ray sources in the serendipitous sample and reduce sensitivity to
diffuse bubbles in distant PNe.

\section{Summary} \label{sec:summary}
The \cat{} fields cover 640 of the 3443 HASH True PNe: 249 Galactic and 391 in the Magellanic Clouds.
We retain 14 Galactic X-ray counterparts, including 12 known XPNe and the new candidates Sa\,3-128 and WeBo\,1.
The eight Magellanic Cloud matches include previously reported X-ray sources,
uncertain associations and a source reclassified as a symbiotic star.

\xmm{} observations that did not target PNe detect 6 out of 231 Galactic PNe, about five times the eRASS1 rate, although only two of the six are new XPN candidates.
For 157 undetected PNe, the median 0.2--2\kev{} APEC 3$\sigma$ limit is $4.6\times10^{-15}$\,\ergs{}; at positions covered by both surveys,
the EPIC limits are about nine times deeper than eRASS1.
For bulge PNe, the absorption-corrected limits are comparable to the luminosities of the brightest known hot bubbles,
so fainter emission from these PNe remains poorly constrained.

The new XPN candidates Sa\,3-128 and WeBo\,1 are point-like sources at the \xmm{} spatial resolution and have harder X-ray spectra than typical hot bubbles.
Sa\,3-128 has $kT=0.63$\kev{}, no significant variability over 14 years and an absorption-corrected luminosity
of $\sim5\times10^{32}$\,erg\,s$^{-1}$ at an assumed distance of 8\,kpc.
The HASH spectra support its PN classification, but crowding leaves the optical counterpart of the X-ray source uncertain.
WeBo\,1 has $kT=2.0$\kev{}, consistent with coronal emission from its active giant companion.
The serendipitous EPIC spectra of NGC\,6543 (2019), BD+30$^\circ$3639 (2013) and Hb\,5 (2018) have not been reported before.
NGC\,6543 gives $kT=0.150$\kev{}, with no significant change in temperature, flux or image peak since 2002.
Hb\,5 shows no flux change since 2003.

\begin{acknowledgments}
We use observations from \xmm, an ESA science mission with instruments and contributions directly funded by ESA Member States and
NASA, and the \cat{} catalogue produced by the \xmm{} Survey Science Centre. We also use the HASH PN database, HILIGT,
the VizieR catalogue service (CDS, accessed through the China-VO mirror), and NASA's HEASARC.
The VPHAS+ images use data products from ESO telescopes at the La Silla Paranal Observatory (programme 177.D-3023).
The IGAPS images come from the Isaac Newton Telescope on La Palma.
This research is based on observations made with the NASA/ESA Hubble Space Telescope obtained from the Space Telescope Science
Institute, which is operated by the Association of Universities for Research in Astronomy, Inc., under NASA contract NAS5--26555.
These observations are associated with programs 6502 and 11122.
This work is based on data from eROSITA, the soft X-ray instrument aboard SRG, a joint Russian-German science mission
supported by the Russian Space Agency (Roskosmos), in the interests of the Russian Academy of Sciences represented
by its Space Research Institute (IKI), and the Deutsches Zentrum f\"ur Luft- und Raumfahrt (DLR). The SRG spacecraft
was built by Lavochkin Association (NPOL) and its subcontractors, and is operated by NPOL with support from the
Max Planck Institute for Extraterrestrial Physics (MPE). The development and construction of the eROSITA X-ray
instrument was led by MPE, with contributions from the Dr. Karl Remeis Observatory Bamberg \& ECAP (FAU Erlangen-Nuernberg),
the University of Hamburg Observatory, the Leibniz Institute for Astrophysics Potsdam (AIP), and the Institute
for Astronomy and Astrophysics of the University of T\"ubingen, with the support of DLR and the Max Planck Society.
The Argelander Institute for Astronomy of the University of Bonn and the Ludwig Maximilians Universit\"at Munich
also participated in the science preparation for eROSITA.

Q.A.P.\ thanks the Hong Kong Research Grants Council for GRF research support under grants 17304024, 17326116, and 17300417.
M.A.G.\ acknowledges financial support from grants CEX2021-001131-S funded by MCIN/AEI/10.13039/501100011033, and PID2022-142925NB-I00 from the Spanish Ministerio de Ciencia, Innovación y Universidades (MICIU) cofunded with FEDER funds.
Y.G.\ was funded by the National Natural Science Foundation of China (grant 62505156) and the Young Elite Scientists Sponsorship Program of the Beijing High Innovation Plan (grant 20250932).

The authors used Anthropic's Claude and OpenAI's Codex to assist with developing and reviewing analysis, data-processing, and plotting
code, searching and checking the literature, preparing figures from observational data, and drafting and editing the manuscript.
The authors reviewed and verified the resulting code, analyses, figures, references, and text, and take full responsibility for
the work. These AI tools are not listed as authors.

\end{acknowledgments}

\begin{contribution}
H.Y. led the catalogue cross-matching, data reduction and X-ray spectral
analysis, prepared the figures and tables, and drafted the manuscript.
Q.A.P. contributed to the assessment of the planetary-nebula sample,
scientific interpretation and manuscript revision.
M.A.G. initiated the study, originally conceived for 4XMM-DR14,
and contributed to the assessment of the X-ray associations, spectral
interpretation and manuscript revision.

Y.G. contributed to methodological discussions and analysis checks.

\end{contribution}

\facilities{XMM-Newton (EPIC), Chandra (ACIS), SRG (eROSITA), Gaia, HST (WFPC2)}
\software{SAS \citep{Gabriel2004}, Gaia archive \citep{GaiaDR3}, CIAO/Sherpa \citep{Fruscione2006,Freeman2001}, XSPEC models \citep{Arnaud1996}, NumPy, Matplotlib, pandas, Astropy}

\clearpage
\bibliography{pn5xmm}{}
\bibliographystyle{aasjournalv7.1}

\end{document}